\documentclass[
aps,prl,reprint,superscriptaddress,amsmath,amssymb,floatfix,raggedbottom,nofootinbib,longbibliography,nobalancelastpage]{revtex4-2}
\usepackage{graphicx}

\usepackage{bm}
\usepackage{amsmath,amssymb}
\usepackage{hyperref}
\usepackage[caption=false]{subfig}
\newsavebox{\figthreebox}%

\begin{document}

\title{Simulating Electron-Phonon Coupled Systems with Neural Quantum States}

\author{Julian Blasek}
\affiliation{Department of Physics and Arnold Sommerfeld Center for Theoretical Physics (ASC),
Ludwig-Maximilians-Universität München, Theresienstr. 37, München D-80333, Germany}
\affiliation{Munich Center for Quantum Science and Technology, Schellingstr. 4, Munich D-80799, Germany}

\author{Hannah Lange}
\affiliation{Department of Physics and Arnold Sommerfeld Center for Theoretical Physics (ASC),
Ludwig-Maximilians-Universität München, Theresienstr. 37, München D-80333, Germany}
\affiliation{Munich Center for Quantum Science and Technology, Schellingstr. 4, Munich D-80799, Germany}
\affiliation{Center for Computational Quantum Physics, Flatiron Institute, 162 5th Avenue, New York, NY 10010, USA}

\author{Tizian Blatz}
\affiliation{Department of Physics and Arnold Sommerfeld Center for Theoretical Physics (ASC),
Ludwig-Maximilians-Universität München, Theresienstr. 37, München D-80333, Germany}
\affiliation{Munich Center for Quantum Science and Technology, Schellingstr. 4, Munich D-80799, Germany}

\author{Annabelle Bohrdt}
\affiliation{Department of Physics and Arnold Sommerfeld Center for Theoretical Physics (ASC),
Ludwig-Maximilians-Universität München, Theresienstr. 37, München D-80333, Germany}
\affiliation{Munich Center for Quantum Science and Technology, Schellingstr. 4, Munich D-80799, Germany}

\date{\today}

\begin{abstract}
While the single-band Hubbard model is widely used to describe the electronic physics of the cuprates, it remains an open question how lattice vibrations modify the emerging physics.
Resolving it requires treating strong electronic correlations and electron-phonon coupling simultaneously in two dimensions, which is difficult with established numerical methods.
We address this challenge with a novel neural quantum state ansatz based on a phonon-dependent neural backflow, where the orbitals depend on both electron and phonon occupations, facilitating the learning and representation of ground states of strongly correlated electron-phonon coupled systems. 
We verify this novel technique against exact results and demonstrate that the phonon-dependent sign structure of a Su-Schrieffer-Heeger coupled ring is learned.
We then apply the phonon-dependent neural backflow to two doped holes in Hubbard-Holstein models with local and finite-range electron-phonon coupling on $10\times10$ tori, where we analyze hole-hole correlations and extract the phonon-mediated interaction between the electrons by determining an effective, purely electronic model through Hamiltonian reconstruction.
Finite-range coupling, unlike local coupling, generates a considerably stronger and longer-ranged effective attraction between charge carriers and a more compact $d$-wave pair. Phonons can thus substantially change the structure of hole pairs in doped correlated systems. Our results pave the way for large-scale simulations of electron-phonon coupled systems and the systematic quantification of phonon-mediated effects on competing electronic states. 
\end{abstract}

\maketitle

\textit{Introduction}---The microscopic mechanism behind high-$T_c$ superconductivity (SC) in the cuprates remains a central open question.
The CuO$_2$ planes, in which SC resides~\cite{keimer2015}, are commonly described by the single-band Hubbard model on a square lattice~\cite{zhang1988}, which potentially captures the $d$-wave SC~\cite{wollman1993} that emerges upon doping~\cite{roth2025,rende2026a}.
This picture is purely electronic and neglects phonons, which can profoundly change the electronic state through the electron-phonon (e-ph) interaction~\cite{gunnarsson2008,costa2020,wang2025}.

Phonons are a leading candidate~\cite{lanzara2001,cuk2004,wang2026a} for the origin of the two kinks in the quasiparticle dispersion of the cuprates revealed by angle-resolved photoemission spectroscopy (ARPES)~\cite{bogdanov2000,cuk2004}.
Although phonons are not believed to be solely responsible for SC, a finite oxygen isotope effect on $T_c$ suggests that they contribute to it~\cite{batlogg1987a}.
Because the stripe and pairing states of the bare Hubbard model are nearly degenerate~\cite{zheng2017,blatz2025}, even small additional terms in the Hamiltonian, such as phonon-mediated interactions between the electrons, may tip the balance~\cite{blatz2025,karakuzu2022}.
In doped cuprate chains~\cite{chen2021} and ladders~\cite{padma2025,scheie2026,theocharakis2026}, a nearest-neighbor attraction $V$ of the order of the hopping has been inferred from spectroscopy and can be generated by a non-local e-ph density coupling~\cite{wang2021,lange2026}.
This raises the general question of which interactions phonons generate between the electrons in a doped two-dimensional Hubbard model, and how these interactions affect the pairing of holes.

However, the regime relevant for the cuprates, an isotropic two-dimensional lattice at finite doping with strong electronic correlations and e-ph interactions, remains challenging for established numerical methods.
These include exact diagonalization (ED) and its extensions~\cite{bonca2001,wang2020,wang2021}, quantum Monte Carlo (QMC)~\cite{mendl2017,karakuzu2022,feng2022,tanjaroonly2025,liu2026,costa2020,lee2021}, dynamical mean-field theory~\cite{sangiovanni2005,werner2007}, tensor network methods such as the density-matrix renormalization group (DMRG)~\cite{lange2026,banerjee2026,jiang2026}, and conventional variational Monte Carlo~\cite{karakuzu2017,ohgoe2017,piccioni2025}.
Neural quantum states (NQS)~\cite{carleo2017} build on the variational Monte Carlo framework with a neural network (NN) as variational state, which can in general be very expressive and represent, for example, certain quantum states with high entanglement content~\cite{deng2017,sharir2022} at a computational cost that grows polynomially with system size~\cite{gu2026a}.
Their Monte Carlo sampling avoids the sign problem~\cite{ohgoe2017}, so that NQS can treat isotropic two-dimensional lattices of many sites with non-local correlations~\cite{gu2026a,gu2026} and an untruncated phonon Hilbert space~\cite{mahajan2025}.
In return, NQS have to learn the sign structure of the ground state, which can be challenging~\cite{szabo2020,westerhout2020}, yet NN-generated orbitals in a determinant or Pfaffian~\cite{luo2019,liu2024,moreno2022,chen2026} have reached state-of-the-art variational energies in the doped two-dimensional Hubbard and $t$-$J$ models~\cite{lange2025,roth2025,gu2026a,rende2026a,viteritti2026}.
Despite this success, applications of NQS to e-ph systems have so far been limited to one dimension~\cite{nomura2020,rzadkowski2022,mahajan2025} or, in higher dimensions, to the dilute limit of one or two electrons~\cite{mahajan2025}.

In this work, we develop NQS with phonon-dependent neural backflow (PDNB), where the orbitals depend on both the electron and the phonon configuration. We demonstrate the capabilities of this ansatz to learn the phonon-dependent sign structure for the example of a Su-Schrieffer-Heeger (SSH) coupled ring, by comparing against exact results for small systems.
We then apply it to Hubbard-Holstein models with local and finite-range e-ph coupling on tori of $10\times10$ sites at half filling and with two doped holes.
We find that finite-range electron-phonon coupling in two dimensions generates significant extended-range effective electron-electron attractions between charge carriers that extend beyond the nearest-neighbor distance, resulting in the formation of tightly bound $d$-wave pairs.

\begin{figure}[!t]
\centering
\includegraphics[width=\columnwidth]{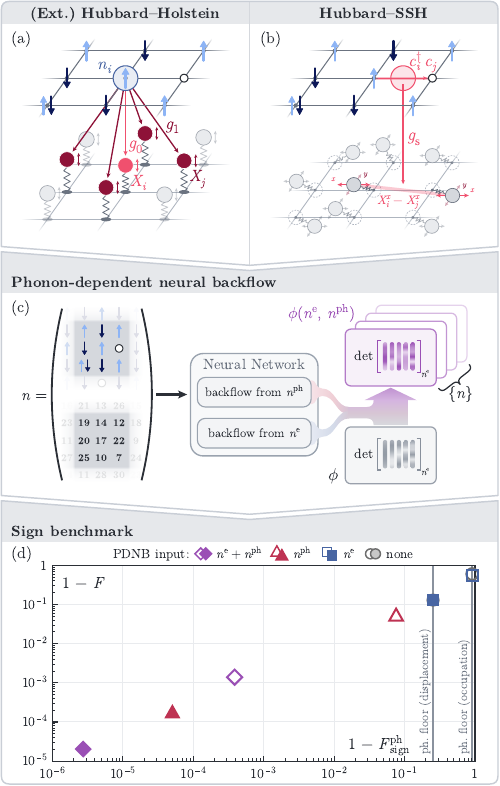}
\caption{Electron-phonon couplings, PDNB and sign benchmark. (a) Density coupling [Eq.~\eqref{eq:Hdens}] and (b) SSH coupling [Eq.~\eqref{eq:Hssh}]. (c) Schematic of the neural backflow. A neural network maps each configuration $n = (n^{\mathrm{e}}, n^{\mathrm{ph}})$ of electrons (arrows) and phonons (numbers) to its own matrix $\phi(n^{\mathrm{e}}, n^{\mathrm{ph}})$ (purple), whereas without neural backflow all configurations share the same matrix $\phi$ (gray). The determinant is taken over the entries selected by the occupied modes $n^{\mathrm{e}}$. (d) Total infidelity $1 - F$ and phononic sign infidelity $1 - F_{\mathrm{sign}}^{\mathrm{ph}}$ [Eq.~\eqref{eq:Fsign_ph}] with respect to ED on the SSH ring with $L = 6$ sites and four electrons (see Appendix~\ref{app:sign}). Gray lines mark the floors of $1 - F_{\mathrm{sign}}^{\mathrm{ph}}$ for wave functions whose sign does not depend on the phonons, one per phonon basis. The markers without neural backflow and with neural backflow only from $n^{\mathrm{e}}$ nearly coincide, since both are limited by these floors. The color encodes the inputs of the neural backflow, and open and filled markers the basis of phonon occupations and displacements, respectively.}
\label{fig:models_sign}
\end{figure}

\textit{Models}---We start from the Fermi-Hubbard (FH) model,
\begin{equation}
\label{eq:HFH}
H_{\mathrm{FH}} = -t \sum_{\langle ij\rangle,\sigma} \bigl(c^\dagger_{i\sigma} c_{j\sigma} + \mathrm{h.c.}\bigr) + U \sum_i n_{i\uparrow} n_{i\downarrow},
\end{equation}
where $\langle ij\rangle$ denotes pairs of nearest-neighbor sites, $c^\dagger_{i\sigma}$ creates an electron of spin $\sigma$ on site $i$, $n_{i\sigma} = c^\dagger_{i\sigma} c_{i\sigma}$, $n_i = n_{i\uparrow} + n_{i\downarrow}$, and $t$ and $U$ are the hopping amplitude and the on-site Coulomb repulsion.
We add Einstein phonons of frequency $\omega_0$ and an e-ph coupling $H_{\mathrm{e\text{-}ph}}$,
\begin{equation}
\label{eq:H}
H = H_{\mathrm{FH}} + \omega_0 \sum_m b^\dagger_m b_m + H_{\mathrm{e\text{-}ph}},
\end{equation}
where $b^\dagger_m$ creates a phonon in mode $m$.
We consider phonons that couple to the electron density [Fig.~\ref{fig:models_sign}(a)] or to the hopping [Fig.~\ref{fig:models_sign}(b)].

For the density (Holstein) coupling, each site $i$ of the square lattice carries one phonon mode with displacement $X_i = b_i + b^\dagger_i$, and the electron density $n_i$ couples to $X_i$ with strength $g_0$ and to $X_j$ on the nearest-neighbor sites $j$ with strength $g_1$,
\begin{equation}
\label{eq:Hdens}
H_{\mathrm{e\text{-}ph}}^{\mathrm{H}} = g_0 \sum_i n_i X_i + g_1 \sum_{\langle ij\rangle} \bigl(n_i X_j + n_j X_i\bigr).
\end{equation}
For $g_1 = 0$, this is the Hubbard-Holstein (HH) model, in which the phonons mediate an on-site attraction that favors a charge-density wave, which at half filling competes with the antiferromagnetism driven by $U$~\cite{ohgoe2017,karakuzu2017,costa2020,wang2020}.
ARPES measurements of doped 1D cuprate chains show a holon-folding branch that is more intense than the Hubbard model predicts and requires an additional nearest-neighbor attraction $V \approx -t$ in a purely electronic model~\cite{chen2021}, consistent with RIXS measurements of the spin excitations~\cite{li2025}.
While downfolding multiband Cu-O models onto a single band yields at most a weak nearest-neighbor attraction~\cite{feiguin2023,lange2026}, electron-phonon coupling to displacements on nearby sites generates an effective attraction of the required strength~\cite{wang2021}.
We refer to the model with $g_1 \neq 0$ as the extended Hubbard-Holstein (xHH) model.
We choose $U/t = 8$, obtained by fitting the spinon and holon energies seen in ARPES on the doped chains~\cite{chen2021}, and take $\omega_0/t = 0.2$, $g_0/t = -0.3$ and $g_1 = g_0/2$ from Ref.~\cite{lange2026}, with couplings of the size estimated for these chains~\cite{wang2021}.

In order to test whether our ansatz is capable of learning the phonon-dependent sign structure of the ground state, we consider the hopping (SSH) coupling~\cite{su1979,capone1997,zhang2021}, for which each site carries one phonon mode per lattice direction $\nu$ with displacement $X_i^{\nu}$, and the hopping between neighboring sites along $\nu$ couples to the difference of their displacements with strength $g_s$,
\begin{equation}
\label{eq:Hssh}
H_{\mathrm{e\text{-}ph}}^{\mathrm{SSH}} = g_s \sum_{i,\nu,\sigma} \bigl(c^\dagger_{i\sigma} c_{i+\hat{\nu},\sigma} + \mathrm{h.c.}\bigr) \bigl(X_i^{\nu} - X_{i+\hat{\nu}}^{\nu}\bigr).
\end{equation}
The modulated hopping favors bond order, which at half filling competes with the antiferromagnetism driven by $U$~\cite{tanjaroonly2025}.
In order to test our ansatz in the most challenging regime, we choose a target state with a strongly phonon-dependent sign, namely a periodic SSH ring of $L = 6$ sites with four electrons, $U/t = 2$, $\omega_0/t = 1$, $g_s/t = -0.4$ and at most eight phonons per mode, where ED is available (see Appendix~\ref{app:wavefunctions}).
In the basis of phonon occupation numbers $n_{m,\mathrm{ph}} = b^\dagger_m b_m$, the sign of this coupling cannot be gauged away~\cite{mahajan2025,zhang2023}, so that the sign structure of the ground state can depend strongly on the phonons, whereas in the basis of phonon displacements $X_m$ this dependence is usually weaker.

\begin{figure*}[t]
\centering
\includegraphics[width=\textwidth]{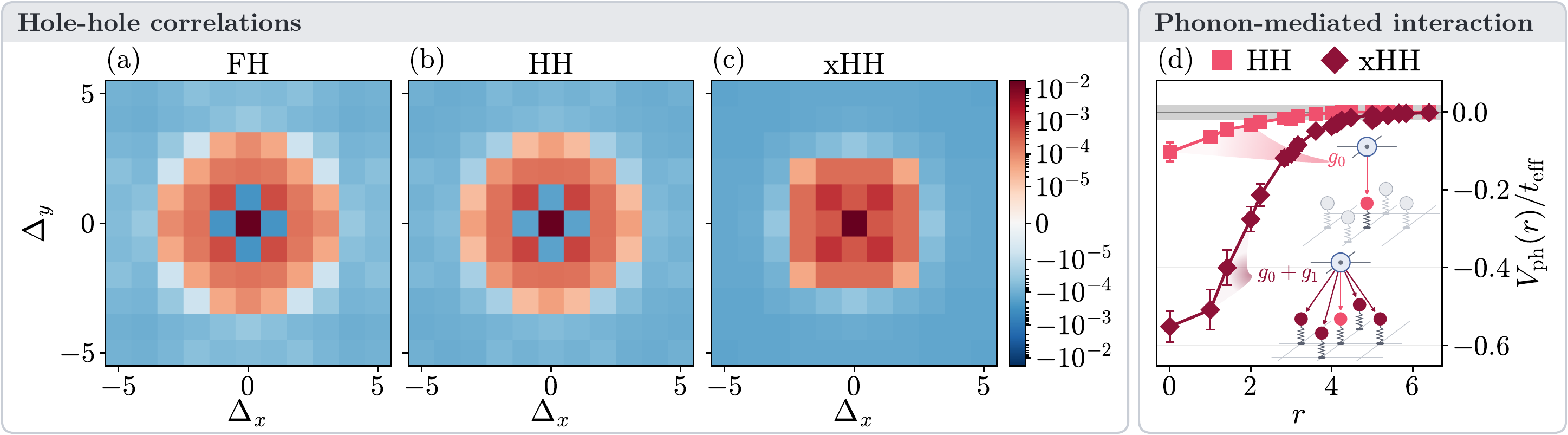}
\caption{Hole-hole correlations and effective interactions for two holes on the $10\times10$ torus. (a)--(c) Doublon-corrected hole-hole correlator as a function of the displacement $(\Delta_x, \Delta_y)$, with a color scale that is linear within $\pm 10^{-5}$ and logarithmic beyond. (d) Phonon contribution $V_{\mathrm{ph}}(r)$ to the effective interaction as a function of the distance $r$, where $V_{\mathrm{ph}}(0)$ is the change of $U_{\mathrm{eff}}$. All panels are averaged over the three runs with the lowest energies, error bars show the standard error of the mean, and the gray band marks the resolution of our method, about $0.02\,t_{\mathrm{eff}}$ (see Appendix~\ref{app:downfolding}).}
\label{fig:benchmark2d_hh_hol_xhol}
\end{figure*}

\textit{Phonon-dependent neural backflow}---We represent the ground states of these models by an NQS with trainable NN parameters $\Theta$, given by the product of a sign part $\Psi_s$, a positive Jastrow factor $J = e^{\Psi_j}$ and a fixed factor of the phonon occupations~\cite{mahajan2025},
\begin{equation}
\label{eq:ansatz}
\Psi_\Theta(n) = \frac{\Psi_s(n)\, J(n)}{\sqrt{\prod_m n_{m,\mathrm{ph}}!}},
\end{equation}
where $n = (n^{\mathrm{e}}, n^{\mathrm{ph}})$ is a configuration in the real-space Fock basis, with the electron occupations $n^{\mathrm{e}} = \{n_{i\uparrow}, n_{i\downarrow}\}_i$ of all $L$ sites $i$ and the occupations $n^{\mathrm{ph}} = \{n_{m,\mathrm{ph}}\}_m$ of all phonon modes $m$.
Except for the comparison with ED and DMRG, we do not truncate the phonon occupations $n_{m,\mathrm{ph}}$, and the Supplemental Material~\cite{supp} shows how the energy and the effective interaction converge with the cutoff $N_{\mathrm{max}}$.

The sign part $\Psi_s$ is the determinant of a matrix that a transformer computes from both $n^{\mathrm{e}}$ and $n^{\mathrm{ph}}$ [Fig.~\ref{fig:models_sign}(c)]~\cite{luo2019,gu2026a,rende2026a}, so that its sign can change with the phonon configuration.
Without neural backflow, all configurations share the same matrix, whereas neural backflow from $n^{\mathrm{e}}$ makes it depend on the electrons and neural backflow from $n^{\mathrm{ph}}$ additionally on the phonons.
The Jastrow exponent $\Psi_j$ is likewise computed from the transformer output (see Appendix~\ref{app:wavefunctions}) and captures correlations that change the amplitudes of $\Psi_\Theta$ but not its signs.

We optimize $\Theta$ by minimizing the energy with SPRING~\cite{goldshlager2024}, a variant of stochastic reconfiguration~\cite{sorella1998}, without any pretraining, and sample configurations from $|\Psi_\Theta|^2$ by Markov chain Monte Carlo with electron hops, spin exchanges and changes of single phonon occupations, combined with blurred sampling~\cite{wan2026}.

On the SSH ring, we quantify deviations from the exact ground state [Fig.~\ref{fig:models_sign}(d)] by the total infidelity $1 - F$, which includes errors of all signs and amplitudes, and the phononic sign infidelity $1 - F_{\mathrm{sign}}^{\mathrm{ph}}$, which measures wrong relative signs between phonon configurations at fixed $n^{\mathrm{e}}$ (see Appendix~\ref{app:sign} for the definitions).
A wave function whose sign does not depend on the phonons misses every such sign change of the ground state, so that $1 - F_{\mathrm{sign}}^{\mathrm{ph}}$ cannot fall below a floor set by the weight of the configurations with the missed signs.
In the basis of phonon occupations, this floor of $0.91$ limits the ansatz both without and with neural backflow only from $n^{\mathrm{e}}$, whereas PDNB reaches $4 \times 10^{-4}$ and raises the fidelity with the exact ground state from $0.40$ to $0.999$.
For comparison, we repeat this test in the basis of phonon displacements, in which the operators $X_i^{\nu}$ of the SSH coupling are diagonal and the floor drops to $0.25$, and with PDNB the infidelity $1 - F_{\mathrm{sign}}^{\mathrm{ph}}$ drops to $3 \times 10^{-6}$.
For this small system with only four electrons, neural backflow from $n^{\mathrm{e}}$ alone hardly reduces the infidelity $1 - F$ and is not needed to capture the signs between electron configurations.
On this ring, our implementation of PDNB captures the phonon-dependent sign structure with only $344$ parameters more than a purely electronic version of $\Psi_s$.
Since PDNB contains neural backflow from $n^{\mathrm{e}}$ or $n^{\mathrm{ph}}$ alone as special cases, it provides a general ansatz for e-ph coupling, and we use it for all following calculations.
For the density coupling, PDNB is in excellent agreement with DMRG in one dimension for energies, correlation functions and parameters of the effective models, and with constrained-path auxiliary-field QMC (AFQMC) energies~\cite{lee2021} in two dimensions (see Appendix~\ref{app:benchmarks}).
PDNB also treats the SSH coupling in two dimensions, where on an $8\times8$ torus at half filling the energy per site lies $\approx 0.01\,t$ below conventional variational Monte Carlo~\cite{piccioniphd} and agrees with determinant QMC (DQMC)~\cite{tanjaroonly2025} within its uncertainty (see Appendix~\ref{app:benchmarks}).

\textit{Phonon-mediated attraction in two dimensions}---We now turn to two holes on a $10\times10$ torus, $N_{\mathrm{e}} = 98$, and compare the physics emerging in the FH, HH and xHH models at the parameters given above.

Figures~\ref{fig:benchmark2d_hh_hol_xhol}(a)--(c) show the doublon-corrected hole-hole correlator~\cite{blatz2025} $C_{\mathrm{h}}(i,j) - C_{\mathrm{d}}(i,j)$ as a function of the displacement between $i$ and $j$, with
\begin{equation}
\label{eq:hh_corr}
C_x(i,j) = \langle n^x_i n^x_j \rangle - \frac{N_x - 1}{N_x} \frac{L}{L-1} \langle n^x_i \rangle \langle n^x_j \rangle,
\end{equation}
where $n^{\mathrm{h}}_i$ and $n^{\mathrm{d}}_i$ count holes and doublons on site $i$ and $N_x = \sum_i \langle n^x_i \rangle$.
In the FH model, the positive hole-hole correlations extend up to three lattice sites along the lattice axes, consistent with DMRG on six-leg cylinders~\cite{blatz2025}.
The correlations are negative on nearest-neighbor and positive on diagonal next-nearest-neighbor sites, as also found with DMRG~\cite{blatz2025,lange2026}.
Local coupling in the HH model preserves this structure and makes the pair only slightly more compact.
In the xHH model, by contrast, the finite-range electron-phonon coupling considerably reduces the size of the pair, with positive hole-hole correlations that extend only up to two lattice sites in either direction, $|\Delta_x|, |\Delta_y| \leq 2$.
On nearest-neighbor sites, the correlations change from negative to positive.

The correlators show how phonons change the hole pair, but not the effective interaction between the electrons that causes this change.
To obtain this interaction, we determine an effective, purely electronic Hubbard model for each state, with hoppings $t_{\mathrm{eff}}$, $t'$ and $t''$, on-site interaction $U_{\mathrm{eff}}$ and density-density interactions $\sum_{i<j} V(r_{ij})\, n_i n_j$ between sites at distance $r_{ij}$, whose parameters minimize the energy variance of this model in the variational state~\cite{qi2019,lange2026} (see Appendix~\ref{app:downfolding}).
To isolate the phonon contribution, we determine the effective model of the FH state in the same way, which yields the interactions $V_{\mathrm{FH}}(r)$, and subtract them, $V_{\mathrm{ph}}(r) = V(r) - V_{\mathrm{FH}}(r)$ in units of $t_{\mathrm{eff}}$ [Fig.~\ref{fig:benchmark2d_hh_hol_xhol}(d)].
We find that phonons mediate an attraction between the electrons, which is considerably stronger and longer ranged for finite-range coupling than for local coupling, as found in one dimension~\cite{wang2021}.
Although the e-ph coupling in the xHH model reaches only the nearest neighbors, the resulting attraction exceeds the resolution of our method, about $0.02\,t_{\mathrm{eff}}$ (see Appendix~\ref{app:downfolding}), up to $r \approx 4$, compared with $r \approx 2$ for the HH model.
Its value $V_{\mathrm{ph}}(1) \approx -0.5\,t_{\mathrm{eff}}$ is of the same order as $V \approx -0.64\,t_{\mathrm{eff}}$ obtained in one dimension~\cite{lange2026}.
When we add the effective $V_{\mathrm{ph}}(r)$ of the xHH model to the FH model without phonons, the pair becomes more compact and the nearest-neighbor correlations turn weakly positive (see Appendix~\ref{app:downfolding}), so that the phonon-mediated attraction explains a considerable part of the change from the FH to the xHH model.
DMRG finds the same change of sign when a stronger nearest-neighbor attraction, $V = -t$, is added to the FH model at the same $U$~\cite{lange2026}.
Consistent with this, the weaker attraction in the HH model changes the pair only slightly.
In all three models, the hole pair has $d_{x^2-y^2}$ symmetry (see Appendix~\ref{app:wavefunctions}), so that coupling to phonons at the parameters considered here changes the size of the pair but not its dominant symmetry.
Accordingly, the pair correlations at large distances are non-zero in the $d_{x^2-y^2}$ channel and consistent with zero in the extended $s$-wave channel (see Appendix~\ref{app:pairing}).
At the same time, the doped holes concentrate increasingly in the antinodal region around $(\pi,0)$ (see Appendix~\ref{app:momentum}), the same trend as found with DMRG when tuning $t'$ makes the pair tightly bound~\cite{blatz2026}.

\textit{Discussion and outlook}---We have introduced NQS with phonon-dependent neural backflow, which learn the phonon-dependent sign structure of an SSH-coupled ring and render the low-energy physics of strongly correlated e-ph systems at finite doping accessible in two dimensions.
For two holes in the two-dimensional xHH model, we find that e-ph coupling to nearest neighbors generates an attraction that extends well beyond them, similar to the one-dimensional model~\cite{wang2021,lange2026}.
Local electron-phonon coupling has only a weak effect on the hole pair, whereas finite-range electron-phonon coupling, for which the mediated effective attraction is stronger and longer ranged, turns the extended pair of the FH model into a compact one.
Although the pair keeps its $d$-wave symmetry, phonons can therefore strongly reshape it.
Finite-range coupling to phonons may also provide a route to the attraction that has been proposed to tune doped Hubbard and $t$-$J$ models across a $d$-wave Feshbach resonance from extended to tightly bound pairs~\cite{homeier2025,blatz2026}.
While phonons are likely not the sole mediators of unconventional SC, we have shown that supplementing a strongly correlated electron background with electron-phonon coupling can induce a significant extended-range attraction in the resulting effective electronic Hamiltonian. Thus, we believe that including phonon effects has the potential to substantially reshape the delicate balance between $d$-wave SC and competing orders observed in Hubbard and $t$-$J$ models. 
The form of the coupling is likely to matter, since the reported effects range from stripes that Holstein phonons enhance or suppress depending on their frequency~\cite{karakuzu2022} to light bipolarons into which SSH phonons can bind electrons even at large $U$~\cite{sous2018,zhang2023}. The phonon-dependent neural backflow introduced in this work paves the way for systematic studies of extended two-dimensional electron-phonon coupled systems, across the full doping range as well as different forms of coupling. 

\textit{Acknowledgments}---We thank Annika Böhler, Francesco Conoscenti, Fabian Grusdt, Ankit Mahajan, Sebastian Paeckel, Riccardo Rende, and Roeland Wiersema for helpful discussions.
This research was supported by the Deutsche Forschungsgemeinschaft (DFG, German Research Foundation) under Germany’s Excellence Strategy EXC-2111 Grant No. 390814868 and through QNNECT – Grant No. 572787055 and the European Research Council (ERC) under the European Union’s Horizon 2020 research and innovation program ERC Starting Grant SimUcQuam (Grant No. 948141) and ERC Starting Grant QuaQuaMA (Grant No. 101217531). 
H. L. acknowledges support from the Flatiron Institute. The Flatiron Institute is a
division of the Simons Foundation. The authors gratefully acknowledge computing resources on JUPITER at the Jülich Supercomputing Centre, provided by the Gauss Centre for Supercomputing e.V. via the John von Neumann Institute for Computing.
JUPITER is supported by the EuroHPC JU and GCS through funding by the European Commission, the German Federal Ministry of Research, Technology and Space, and the Ministry of Culture and Science of the State of North Rhine-Westphalia.

\textit{Data availability}---The data that support the findings of this work are available from the authors upon reasonable request.

\textit{Code availability}---The NQS simulations used our electron-phonon extension of the Tachys library~\cite{tachys} and required less than $500$ GPU hours on NVIDIA GH200 GPUs.

\bibliography{library}%

\section*{End Matter}
\newcounter{app}\renewcommand{\theapp}{\Alph{app}}\counterwithin*{equation}{app}
\renewcommand{\theequation}{\theapp\arabic{equation}}\renewcommand{\theHequation}{\theequation}
\newcommand{\apphead}[1]{\leavevmode\refstepcounter{app}\textit{Appendix \theapp: #1}}

\apphead{Wave functions}\label{app:wavefunctions}---We use the symmetry-preserving neural backflow pairing ansatz of Ref.~\cite{rende2026a}, in which the sign part $\Psi_s(n) = \det f(n)$ is the determinant of a pairing matrix $f_{ij}(n)$ between the sites $i$ and $j$ of spin-up and spin-down electrons, computed from the output $\mathbf{y}_{i\sigma}(n)$ of a transformer.
The transformer takes both $n^{\mathrm{e}}$ and $n^{\mathrm{ph}}$ as input, and its output gives both $\Psi_s(n)$ and the Jastrow exponent $\Psi_j(n)$.
In the sign benchmark, we instead compute $\Psi_j$ with a separate transformer that always receives both inputs, which ensures that the neural backflow in $\Psi_s$ only sees the selected inputs while $\Psi_j$ has the same architecture and inputs in all variants.
For neural backflow from $n^{\mathrm{e}}$ only, we omit the phonon input of the transformer that computes $\Psi_s$, and without neural backflow, we replace $f_{ij}(n)$ by trainable parameters $F_{i-j}$ that do not depend on $n$.
In the basis of phonon displacements, the eigenvalues $x_m$ of $X_m = b_m + b^\dagger_m$ replace $n_{m,\mathrm{ph}}$, and the fixed factor becomes the amplitude $\prod_m \langle x_m|0\rangle > 0$ of the phonon vacuum.
The cutoff of eight phonons per mode on the SSH ring is justified, since raising it from seven to eight changes the exact ground-state energy by a relative $2 \times 10^{-6}$ and the phononic floor in both bases by less than $10^{-4}$ (see Appendix~\ref{app:sign}).

Following Ref.~\cite{bohler2026}, we optimize $\Psi_\Theta$ without symmetry constraints and then identify the symmetry sector of the resulting state, here from its weights $w_\Gamma$ in the irreducible representations $\Gamma$ of $C_{4v}$, which we estimate from the Monte Carlo averages of $\Psi_\Theta(g n)/\Psi_\Theta(n)$ for all $g \in C_{4v}$.
Averaged over the three runs with the lowest energies on the $10\times10$ torus, we find $w_{B_1} \geq 0.99$ at half filling and $w_{A_1} \geq 0.97$ for two holes in all three models.
Relative to the half-filled state, the hole pair therefore has $d_{x^2-y^2}$ symmetry ($B_1$).

All transformers have two layers, an embedding dimension of $32$ and four attention heads.
We optimize for at most $3000$ steps with $2^{13}$ samples per step, using SPRING with learning rate $10^{-2}$ for the SSH ring and the FH model and $5 \times 10^{-3}$ for the HH and xHH models, momentum $0.9$ and diagonal shift $10^{-3}$, and blurred sampling with probability $q = 0.3$.
All expectation values are evaluated with $2^{20}$ samples at fixed parameters, except the pair correlations, for which we use $2^{16}$ samples.

\apphead{Sign benchmark}\label{app:sign}---To quantify the sign structure in Fig.~\ref{fig:models_sign}(d), we compare $\Psi_\Theta$ with the exact ground state $\Psi_0$ at the same phonon cutoff.
We expand both states in all configurations, $|\Psi\rangle = \sum_{n^{\mathrm{e}}, n^{\mathrm{ph}}} \Psi(n^{\mathrm{e}}, n^{\mathrm{ph}})\, |n^{\mathrm{e}}, n^{\mathrm{ph}}\rangle$, and arrange the signed weights $z(n) = |\Psi_0(n)|^2 \operatorname{sgn}[\Psi_0(n) \Psi_\Theta(n)]$ in a matrix with one row per electron configuration and one column per phonon configuration,
\begin{equation}
\label{eq:zmatrix}
\begin{pmatrix}
z(n^{\mathrm{e}}_1, n^{\mathrm{ph}}_1) & z(n^{\mathrm{e}}_1, n^{\mathrm{ph}}_2) & \cdots \\[4pt]
z(n^{\mathrm{e}}_2, n^{\mathrm{ph}}_1) & z(n^{\mathrm{e}}_2, n^{\mathrm{ph}}_2) & \cdots \\
\vdots & \vdots & \ddots
\end{pmatrix}
\begin{matrix}
\to Z(n^{\mathrm{e}}_1) \\[4pt]
\to Z(n^{\mathrm{e}}_2) \\
\vdots
\end{matrix},
\end{equation}
where the arrows denote the sum over each row, $Z(n^{\mathrm{e}}) = \sum_{n^{\mathrm{ph}}} z(n^{\mathrm{e}}, n^{\mathrm{ph}})$.
Within a row, weights of opposite sign cancel, so that $|Z(n^{\mathrm{e}})|$ reaches the full weight $\sum_{n^{\mathrm{ph}}} |\Psi_0(n)|^2$ of the row only if $\Psi_\Theta$ has the correct relative signs between all phonon configurations.
We therefore define the phononic sign fidelity
\begin{equation}
\label{eq:Fsign_ph}
F_{\mathrm{sign}}^{\mathrm{ph}} = \Bigl(\sum_{n^{\mathrm{e}}} |Z(n^{\mathrm{e}})|\Bigr)^2,
\end{equation}
which does not change if $\Psi_\Theta$ has the wrong sign for an entire row, since this only reverses the sign of $Z(n^{\mathrm{e}})$ and not its magnitude $|Z(n^{\mathrm{e}})|$.
Such errors instead lower the total fidelity $F = |\langle \Psi_0 | \Psi_\Theta \rangle|^2$ of the normalized states, which also includes errors of the amplitudes.
The phononic floor is the infidelity $1 - F_{\mathrm{sign}}^{\mathrm{ph}}$ of any wave function whose sign does not depend on $n^{\mathrm{ph}}$.
On the SSH ring, it is $0.91$ in the basis of phonon occupations and $0.25$ in the basis of phonon displacements.

\apphead{Benchmarks}\label{app:benchmarks}---In one dimension, we compare with DMRG for the xHH model at the parameters of the main text on an open chain of $L = 30$ sites with $N_{\mathrm{e}} = 30$, $29$ and $28$ and at most $32$ phonons per mode and find relative energy deviations smaller than $10^{-3}$.
On the same chains, the relative deviations of the electron and phonon densities and of the nearest-neighbor density and spin correlations, averaged over the chain and the three fillings, are smaller than $10^{-2}$.
The parameters of the effective models agree within $0.01\,t_{\mathrm{eff}}$.
In two dimensions, we compare with the AFQMC energies of Ref.~\cite{lee2021} for the HH model on a $4\times4$ torus with $U/t = 4$, $\omega_0/t = 0.1$ and $N_{\mathrm{e}} = 16$ and $14$.
PDNB agrees with AFQMC within the systematic uncertainty given in Ref.~\cite{lee2021}.
For the SSH coupling on an $8\times8$ torus at half filling with $U/t = 4$, $\omega_0/t = 0.5$ and $g_s/t = -0.158$, we compare with the variational Monte Carlo (VMC) energy of Ref.~\cite{piccioniphd} and with the DQMC energy from the simulations of Ref.~\cite{tanjaroonly2025}, which Ref.~\cite{piccioniphd} gives relative to the VMC energy.
The PDNB energy per site lies $0.009\,t$ below the VMC energy and within the uncertainty of the DQMC energy, which was obtained at the temperature $T = t/16$.
The energies are compared in the Supplemental Material~\cite{supp}.

\apphead{Effective models}\label{app:downfolding}---We determine effective models of the form
\begin{equation}
\label{eq:Heff}
\begin{split}
H_{\mathrm{eff}} = &-\sum_{i<j,\sigma} t_{ij} \bigl(c^\dagger_{i\sigma} c_{j\sigma} + \mathrm{h.c.}\bigr) + U_{\mathrm{eff}} \sum_i n_{i\uparrow} n_{i\downarrow} \\
&+ \sum_{i<j} V(r_{ij})\, n_i n_j,
\end{split}
\end{equation}
where $t_{ij} = t_{\mathrm{eff}}$, $t'$ and $t''$ for nearest, next-nearest and third-nearest neighbors, and $V(r_{ij})$ takes one value for each set of symmetry-equivalent displacements.
We determine the parameters by minimizing the variance $\langle H_{\mathrm{eff}}^2 \rangle - \langle H_{\mathrm{eff}} \rangle^2$ in the variational state, which generally stays finite for coupled electrons and phonons because $H_{\mathrm{eff}}$ acts only on the electrons.
To exclude the trivial solution $H_{\mathrm{eff}} = 0$, we fix $t_{\mathrm{eff}}$, so that the remaining parameters follow in units of $t_{\mathrm{eff}}$ from a linear least-squares problem.
The variance also cannot determine a constant shift of $H_{\mathrm{eff}}$, which leaves the variance of any state unchanged.
A common shift of $U_{\mathrm{eff}}$ and all $V(r)$ is such a constant at fixed $N_{\mathrm{e}}$, and we fix it by setting $V = 0$ at the largest displacement $(5,5)$.
Refs.~\cite{qi2019,lange2026} instead fix the norm of all parameters, which here fails to recover the FH parameters from the FH state, whereas our scheme recovers them up to $0.02\,t_{\mathrm{eff}}$, which we take as its resolution.
Subtracting the FH parameters removes deviations common to all models, and since the statistical error of the $2^{20}$ samples per state is negligible compared with the spread between independent optimizations, we show the mean and standard error of $V_{\mathrm{ph}}(r)$ over the three runs with the lowest energies for each model.

\begin{figure}[t]
\centering
\includegraphics[width=\columnwidth]{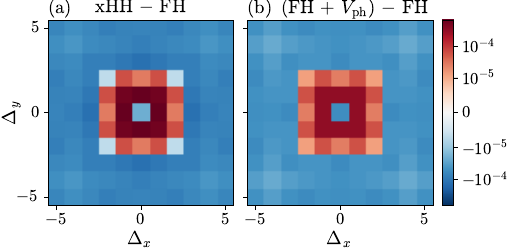}
\caption{Change of the hole-hole correlations relative to the FH model. Difference of the doublon-corrected hole-hole correlator of Fig.~\ref{fig:benchmark2d_hh_hol_xhol} between (a) the xHH model and the FH model and (b) the FH model with $V_{\mathrm{ph}}(r)$ of the xHH model and the FH model without it. The FH and xHH correlators are averaged over the three runs with the lowest energies, whereas the FH model with $V_{\mathrm{ph}}(r)$ is a single state.}
\label{fig:hh_vph}
\end{figure}

To test whether this attraction makes the pair compact, we add $V_{\mathrm{ph}}(r)$ of one xHH state for $r < 4$, including the change of $U_{\mathrm{eff}}$, to the FH model and optimize a single two-hole state.
The pair becomes more compact than in the FH model (Fig.~\ref{fig:hh_vph}) and the nearest-neighbor hole-hole correlations become weakly positive.
That they remain smaller than in the xHH model may reflect retardation, since $V_{\mathrm{ph}}(r)$ acts instantaneously, whereas the slow phonons with $\omega_0 = 0.2\,t$ retain the lattice distortion around a hole after it has moved on.
Determining the effective model of this state in the same way recovers the added interactions within $0.05\,t_{\mathrm{eff}}$ on site and $0.03\,t_{\mathrm{eff}}$ at all other distances.

\begin{figure}[t]
\centering
\includegraphics[width=\columnwidth]{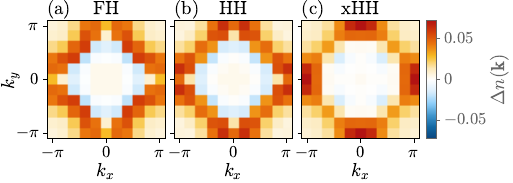}
\caption{Momentum distribution of two holes on the $10\times10$ torus. $\Delta n(\mathbf{k})$ [Eq.~\eqref{eq:dnk}] for the (a) FH, (b) HH and (c) xHH models, averaged over the point-group symmetries of the square lattice.}
\label{fig:momentum}
\end{figure}

\apphead{Momentum distribution of the holes}\label{app:momentum}---To identify the momenta that the two holes occupy, we subtract the momentum distribution of the electrons with two holes, $N_{\mathrm{e}} = 98$, from that at half filling, $N_{\mathrm{e}} = 100$,
\begin{equation}
\label{eq:dnk}
\Delta n(\mathbf{k}) = n_{0\mathrm{h}}(\mathbf{k}) - n_{2\mathrm{h}}(\mathbf{k}), \quad
n(\mathbf{k}) = \sum_\sigma \langle c^\dagger_{\mathbf{k}\sigma} c_{\mathbf{k}\sigma} \rangle,
\end{equation}
which sums to two over all momenta (Fig.~\ref{fig:momentum}).
From the FH to the HH and the xHH model, the weight around $(\pi,0)$ and $(0,\pi)$ increases.
DMRG calculations of the same quantity for the FH model on an $8\times8$ lattice with open boundaries show the same trend between $t' = 0$ and $t' = 0.2\,t$, where the pair becomes tightly bound~\cite{blatz2026}.

\begin{figure}[t]
\centering
\includegraphics[width=\columnwidth]{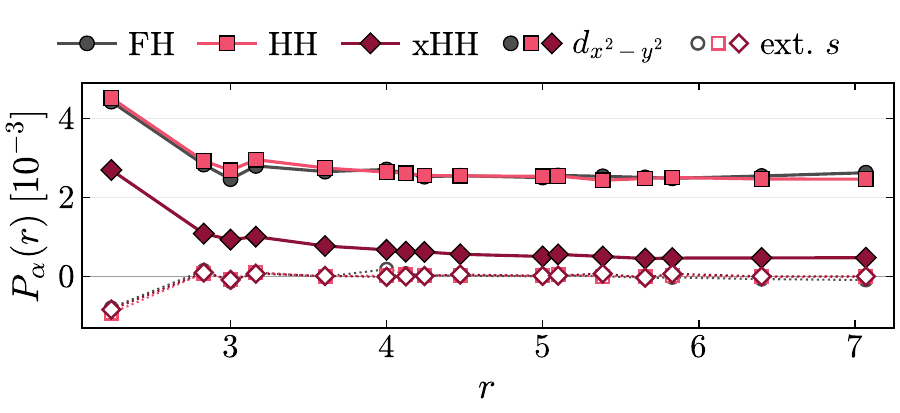}
\caption{Pair correlations of two holes on the $10\times10$ torus. $P_\alpha(r)$ [Eq.~\eqref{eq:pair_corr}] in the $d_{x^2-y^2}$ (filled) and extended $s$-wave (open) channels for the FH, HH and xHH models, averaged over all displacements of length $r$. At $r \leq 2$, which is not shown, the two pairs can share lattice sites.}
\label{fig:pairing}
\end{figure}

\apphead{Pair correlations}\label{app:pairing}---To determine the pairing channel, we evaluate the pair correlations
\begin{equation}
\label{eq:pair_corr}
\begin{split}
P_\alpha(\mathbf{r}) &= \frac{1}{L} \sum_i \langle \Delta^\dagger_\alpha(i)\, \Delta_\alpha(i+\mathbf{r}) \rangle, \\
\Delta_\alpha(i) &= \frac{1}{2\sqrt{2}} \sum_{\boldsymbol{\delta}} f_\alpha(\boldsymbol{\delta}) \left( c_{i\uparrow} c_{i+\boldsymbol{\delta}\downarrow} - c_{i\downarrow} c_{i+\boldsymbol{\delta}\uparrow} \right),
\end{split}
\end{equation}
where $\boldsymbol{\delta}$ runs over the four nearest neighbors, with $f_d = 1$ along $x$ and $f_d = -1$ along $y$ for the $d_{x^2-y^2}$ channel and $f_s = 1$ for the extended $s$-wave channel.
In all three models, $P_d$ approaches a non-zero value at large distances, whereas $P_s$ is consistent with zero (Fig.~\ref{fig:pairing}).
The value of $P_d$ at large distances is similar in the FH and HH models but considerably smaller in the xHH model.
For a single hole pair, these correlations reflect the structure of the pair and not long-range SC order.

\end{document}


\title{Supplemental Material for ``Simulating Electron-Phonon Coupled Systems with Neural Quantum States''}

\author{Julian Blasek}
\affiliation{Department of Physics and Arnold Sommerfeld Center for Theoretical Physics (ASC),
Ludwig-Maximilians-Universität München, Theresienstr. 37, München D-80333, Germany}
\affiliation{Munich Center for Quantum Science and Technology, Schellingstr. 4, Munich D-80799, Germany}

\author{Hannah Lange}
\affiliation{Department of Physics and Arnold Sommerfeld Center for Theoretical Physics (ASC),
Ludwig-Maximilians-Universität München, Theresienstr. 37, München D-80333, Germany}
\affiliation{Munich Center for Quantum Science and Technology, Schellingstr. 4, Munich D-80799, Germany}
\affiliation{Center for Computational Quantum Physics, Flatiron Institute, 162 5th Avenue, New York, NY 10010, USA}

\author{Tizian Blatz}
\affiliation{Department of Physics and Arnold Sommerfeld Center for Theoretical Physics (ASC),
Ludwig-Maximilians-Universität München, Theresienstr. 37, München D-80333, Germany}
\affiliation{Munich Center for Quantum Science and Technology, Schellingstr. 4, Munich D-80799, Germany}

\author{Annabelle Bohrdt}
\affiliation{Department of Physics and Arnold Sommerfeld Center for Theoretical Physics (ASC),
Ludwig-Maximilians-Universität München, Theresienstr. 37, München D-80333, Germany}
\affiliation{Munich Center for Quantum Science and Technology, Schellingstr. 4, Munich D-80799, Germany}

\date{\today}

\maketitle

All calculations in this Supplemental Material use PDNB with a Jastrow factor, but some of them differ from those of the main text in the network architecture and the code version.

\section{Convergence with the phonon cutoff}
\label{sec:cutoff}

\begin{figure}[!b]
\centering
\includegraphics[width=\columnwidth]{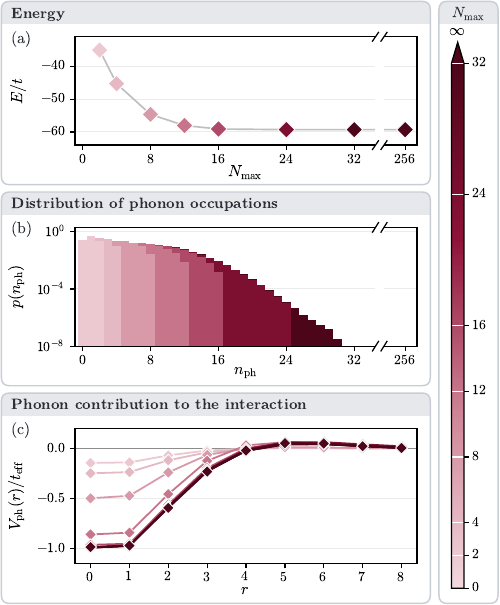}
\caption{Convergence with the phonon cutoff $N_{\mathrm{max}}$ for the xHH model on an open chain with $L = 30$ and $N_{\mathrm{e}} = 28$ at the parameters of the main text. (a) Energy. (b) Distribution $p(n_{\mathrm{ph}})$ of the phonon occupations, averaged over all modes. For $N_{\mathrm{max}} = 256$, the distribution also ends at $n_{\mathrm{ph}} = 30$ in our samples. The axes in (a) and (b) are broken between $32$ and $256$. (c) Phonon contribution $V_{\mathrm{ph}}(r)$ to the effective interaction as a function of the distance $r$, where $V_{\mathrm{ph}}(0)$ is the change of $U_{\mathrm{eff}}$ and interactions up to $r = 8$ are included. The color encodes $N_{\mathrm{max}}$ and is the same for all $N_{\mathrm{max}} \geq 32$.}
\label{fig:cutoff}
\end{figure}

Since the wave function $\Psi_\Theta$ of the main text is defined for all phonon occupations and the energy estimate does not become more expensive with larger accessible occupations, our calculations require no phonon cutoff.
We can nevertheless restrict the sampling to $n_{m,\mathrm{ph}} \leq N_{\mathrm{max}}$ and then raise $N_{\mathrm{max}}$ to admit higher phonon occupations step by step, which shows how the phonons shape the ground state.
For the xHH model on an open chain of $L = 30$ sites with two holes, the energy decreases with $N_{\mathrm{max}}$ while the attraction $V_{\mathrm{ph}}(r)$ builds up, and both converge once $N_{\mathrm{max}}$ exceeds the occupations that carry significant weight in the ground state (Fig.~\ref{fig:cutoff}).

\section{Blurred sampling}
\label{sec:blurred}

\begin{figure}[t]
\centering
\includegraphics[width=\columnwidth]{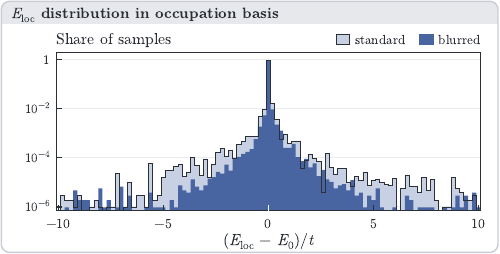}
\caption{Distribution of the local energy $E_{\mathrm{loc}}$ relative to the exact ground-state energy $E_0$ for the Hubbard-SSH model on a ring with $L = 6$, $N_{\mathrm{e}} = 6$, $U/t = 8$, $\omega_0/t = 1$ and $g_s/t = -0.25$, in the basis of phonon occupations. The wave functions are optimized with standard sampling (light, black outline) and with blurred sampling (dark), here with $q = 0.5$ and uniform transitions, and all distributions are sampled from $|\Psi_\Theta|^2$ without blurring. About $0.01\%$ of the samples or fewer lie outside the plotted range.}
\label{fig:local_energy}
\end{figure}

Blurred sampling~\cite{wan2026} moves each sampled configuration with probability $q$ to another configuration connected to it by the Hamiltonian and corrects for this by reweighting.
Even with uniform transitions, blurred sampling reduces the number of large outliers of the local energy in the basis of phonon occupations (Fig.~\ref{fig:local_energy}).
Since the matrix elements of the Hamiltonian differ in magnitude, and those of the electron-phonon coupling grow with the phonon occupation, we follow the suggestion of Ref.~\cite{wan2026} and draw the new configuration $n'$ with a probability proportional to $|\langle n'|H|n\rangle|$ in the calculations of the main text.
We have not systematically assessed whether this improves on uniform transitions.

\section{Benchmarks}
\label{sec:benchmarks}

Figure~\ref{fig:benchmarks} compares the energies of PDNB with those of DMRG, AFQMC, VMC and DQMC for the Holstein and the SSH coupling.
In one dimension, the relative deviations from DMRG are smaller than $10^{-3}$.
In two dimensions, PDNB agrees with AFQMC within the systematic uncertainty given in Ref.~\cite{lee2021}.
For the SSH coupling, we obtain the DQMC energy~\cite{tanjaroonly2025} from the VMC energy and its relative deviation from DQMC given in Ref.~\cite{piccioniphd}, where DQMC is performed at a temperature of $T = t/16$.

\section{Pair correlations}
\label{sec:pairing}

For a superconducting state at finite doping, the square root of the $d$-wave pair correlations $P_d(r)$ [Eq.~(F1) of the main text] at large distances gives the superconducting order parameter.
Averaged over all displacements with $r \geq 4$ on the $10\times10$ torus, we obtain $\sqrt{P_d} \approx 0.051$, $0.050$ and $0.023$ for two holes in the FH, HH and xHH models.
Since $P_d$ at large distances vanishes with increasing system size for a fixed number of holes, these values characterize a single pair on this torus and not an order parameter in the thermodynamic limit.

\bibliography{library}

\newpage
\noindent\begin{minipage}{\columnwidth}
\centering
\makeatletter\def\@captype{figure}\makeatother
\includegraphics[width=\columnwidth]{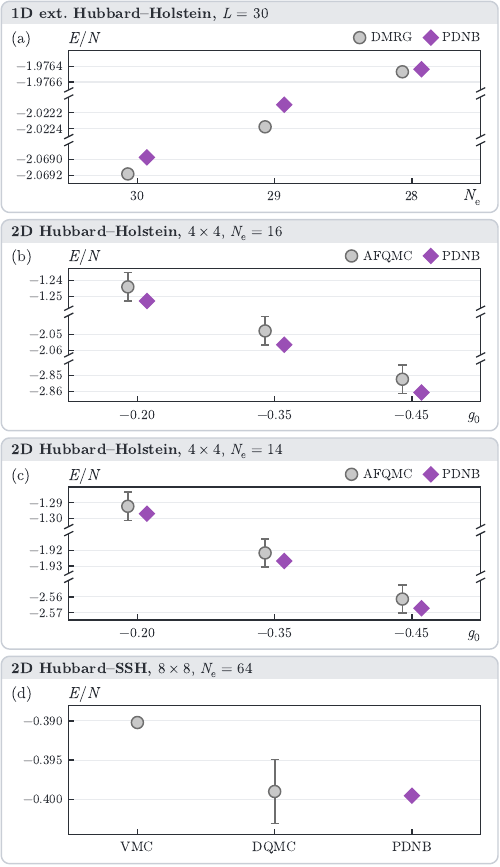}
\caption{Energy per site $E/N$ from PDNB compared with reference methods, in units of $t$. (a) xHH model on an open chain at the parameters of the main text. (b), (c) HH model on a torus with $U/t = 4$ and $\omega_0/t = 0.1$, compared with AFQMC~\cite{lee2021}. The error bars show the systematic uncertainty of about $0.009\,t$ per site given there. (d) Hubbard-SSH model on a torus with $U/t = 4$, $\omega_0/t = 0.5$ and $g_s/t = -0.158$, compared with VMC~\cite{piccioniphd} and DQMC~\cite{tanjaroonly2025}, where all energies include the zero-point energy of the phonons. The vertical axes in (a)--(c) are broken.}
\label{fig:benchmarks}
\end{minipage}